\documentclass[aip,reprint]{revtex4-2}
\usepackage{amsmath}
\usepackage{graphicx}
\usepackage{amssymb}
\usepackage{svg}
\usepackage{xcolor}
\usepackage{comment}
\usepackage{booktabs}
\usepackage{hyperref}
\hypersetup{colorlinks=true, linkcolor=black!60!black, citecolor=black!60!black, urlcolor=black!60!black}
\usepackage{soul}

\begin{document}

\title{Adaptive Skyrmion Transport Through Disordered Pinning Landscapes Using Reinforcement Learning}

\author{Finn Boyer}
\affiliation{Faculty of Physics and Center for Nanointegration Duisburg-Essen (CENIDE), University of Duisburg-Essen, 47057 Duisburg, Germany}

\author{Philipp Gessler}
\affiliation{Faculty of Physics and Center for Nanointegration Duisburg-Essen (CENIDE), University of Duisburg-Essen, 47057 Duisburg, Germany}

\author{Ross Knapman}
\affiliation{Faculty of Physics and Center for Nanointegration Duisburg-Essen (CENIDE), University of Duisburg-Essen, 47057 Duisburg, Germany}
\affiliation{Institute of Mechanics, Faculty of Engineering,
University of Duisburg-Essen, 45141 Essen, Germany}

\author{Karin Everschor-Sitte}
\affiliation{Faculty of Physics and Center for Nanointegration Duisburg-Essen (CENIDE), University of Duisburg-Essen, 47057 Duisburg, Germany}

\author{Atreya Majumdar}
\email[]{atreya.majumdar@uni-due.de}
\affiliation{Faculty of Physics and Center for Nanointegration Duisburg-Essen (CENIDE), University of Duisburg-Essen, 47057 Duisburg, Germany}

\date{\today}

\begin{abstract}
Reliable transport of magnetic solitons such as skyrmions is hindered by material inhomogeneities that can pin or deflect their motion. Here, we demonstrate that reinforcement learning exploits the skyrmion's motion to achieve adaptive transport without prior knowledge of the defect landscape. Using only recent skyrmion motion and applied currents, the controller adjusts the drive-direction. A strategy trained exclusively on single defects transfers to multi-defect landscapes without retraining, while curriculum learning further improves transport through complex disorder. The controller also remains robust to unseen defect strengths and spatial extents. It substantially outperforms constant-direction driving and achieves average travel times close to those of a fully informed numerical benchmark for successfully completed trajectories. These results establish dynamical feedback as an effective strategy for reliable and efficient skyrmion transport through disorder.

\end{abstract}


\maketitle 

\section{Introduction}

Magnetic skyrmions are nanoscale topological spin textures that can behave as mobile quasiparticles and have attracted considerable interest as information carriers in spintronic devices~\cite{muhlbauer2009skyrmion, nagaosa2013topological, fert2017magnetic, koraltan2026the, everschor2018perspective}. Their small size, topological stability, and ability to be manipulated by electrical currents make controlled skyrmion motion attractive for applications including racetrack memories and unconventional computing~\cite{fert2013skyrmions, lee2023perspective, majumdar2026neuromorphic, everschor2024topological, grollier2020neuromorphic, pignedoli2026leveraging}. 
However, achieving reliable control over skyrmion motion remains challenging, as their dynamics are strongly influenced by spatial inhomogeneities associated with defects, disorder, grain structure, and edge roughness~\cite{reichhardt2022statics, kim2017current, del2022defect, gruber2022skyrmion}. 
Such inhomogeneities can reduce the skyrmion velocity, deflect its trajectory, or lead to pinning, thereby compromising reliable transport. Although prior knowledge of the pinning landscape would enable tailored driving protocols, obtaining such detailed information is often impractical in disordered systems. This raises the question of whether the skyrmion’s dynamical response to local pinning forces can itself provide sufficient information for adaptive control.

Reinforcement learning (RL) provides a framework for learning control strategies through repeated interaction with a dynamical system~\cite{sutton1998reinforcement, li2017deep, silver2017mastering}. A controller learns to select actions from observations, guided by rewards that reflect the desired outcome. In magnetism, RL has been applied to the optimization of magnetic configurations~\cite{fan2023searching}, the design of driving protocols for magnetization switching~\cite{ender2022reinforcement}, and the controlled creation of magnetic skyrmions~\cite{song2026optimized, wang2025reinforcement}. Extending learned control to skyrmion transport requires adapting the applied current to the evolving motion of an existing spin texture as it encounters material inhomogeneities.

In this work, we theoretically demonstrate that an RL controller can achieve reliable current-driven skyrmion transport through disordered pinning landscapes.
The landscape is \textit{unknown} to the controller, as it has no access to defect positions or properties and adjusts the current direction solely from recent skyrmion motion and applied currents.
We show that a strategy trained on randomly positioned single defects transfers without further learning to landscapes containing multiple defects, while curriculum learning~\cite{bengio2009curriculum, wang2021survey} improves transport by progressively increasing the complexity of the training landscapes. Furthermore, the controller also remains effective across a broad range of defect strengths and spatial extents not encountered during training, demonstrating robustness to variations in pinning conditions without retraining. Finally, comparison with minimum-time trajectories numerically optimized using full landscape knowledge shows that the learned controller achieves efficient transport from local dynamical feedback.

We begin by introducing the navigation task and examining how learning to navigate a single defect extends to more complex landscapes through transfer and curriculum learning. We then assess robustness to changes in defect properties and compare transport times with a numerically optimized minimum-time benchmark.

\begin{figure*}[t]
    \includegraphics{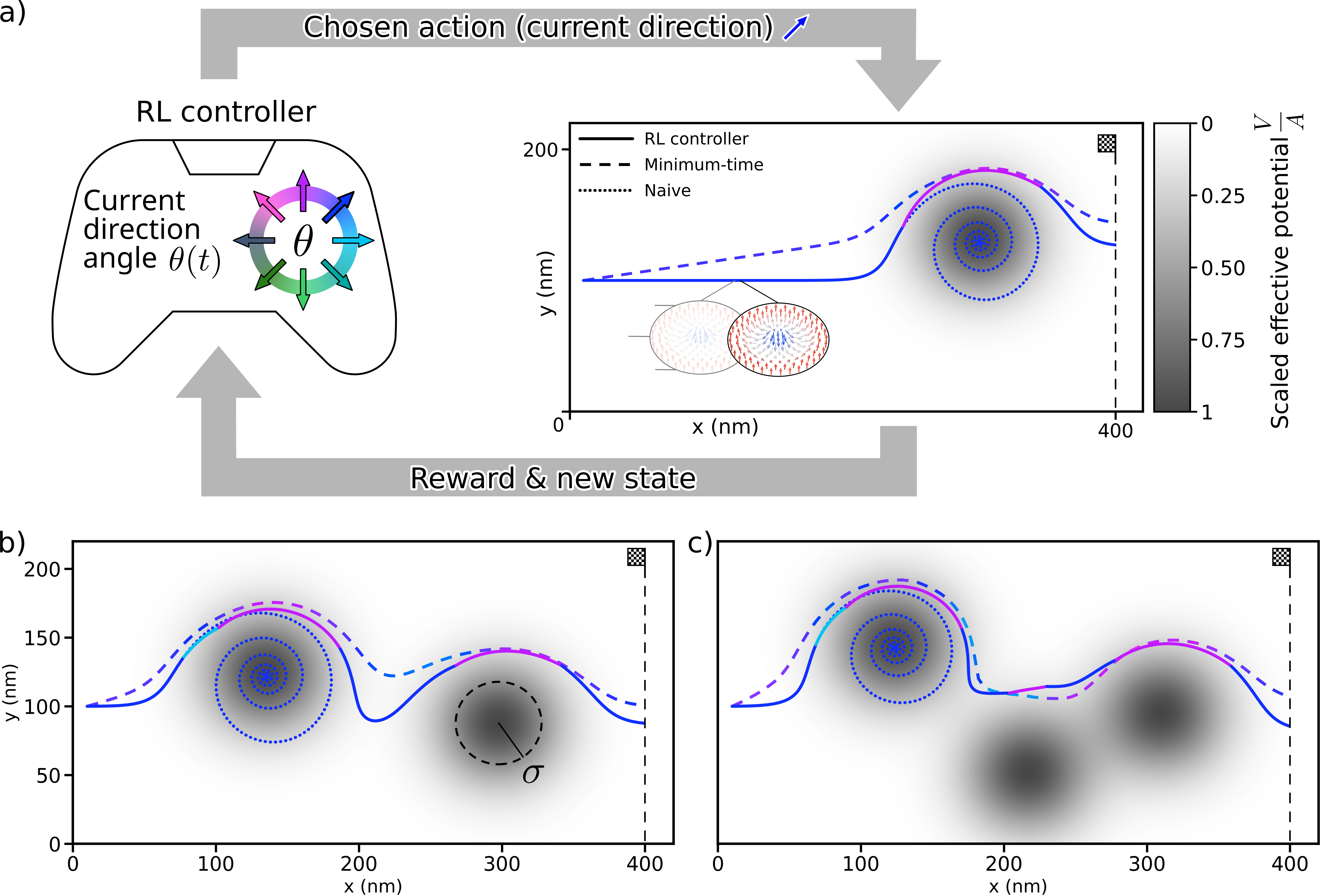}
    \caption{
    \textbf{Feedback-controlled skyrmion motion through disordered pinning landscapes} a) Schematic of the feedback-control loop linking the RL controller (left) to current-driven skyrmion motion through a single-defect landscape (right). The RL controller selects an action corresponding to one of eight discrete driving-current directions, specified by the angle $\theta(t)$, at fixed spin-transfer-torque magnitude, as indicated by the colour wheel. It bases its decisions on a short history of skyrmion motion and previously applied currents. Each action is held for a control interval $\Delta t$, after which the resulting motion provides the next observation and, during training, a reward signal. Insets illustrate the skyrmion spin texture and its displacement during one control interval. Solid lines show the RL trajectories, dashed lines the numerically optimized minimum-time trajectories, and dotted lines the trajectories produced by the naive constant-direction reference. The minimum-time benchmark uses full knowledge of the pinning landscape, whereas the RL controller relies exclusively on dynamical feedback.  Trajectory colors encode the applied current direction according to the color wheel. Grey shading represents the effective pinning potential $V$, scaled by the single-defect strength $A$, with darker regions indicating stronger attractive pinning. b, c) Corresponding representative trajectories through landscapes containing two and three defects, respectively, using the same line styles and colour conventions as in a). The spatial extent $\sigma$ of a Gaussian pinning site is indicated in b). In all three landscapes, the learned controller guides the skyrmion to the right-hand target boundary, whereas the naive reference becomes pinned.}
    \label{fig:figure1}
\end{figure*}

\section{Results}

\subsection{Formulation of the skyrmion navigation task}
\label{sec:results_formulation_of_task}

We investigate current-driven skyrmion transport through a two-dimensional magnetic track containing randomly positioned pinning sites. The skyrmion starts from a fixed position near the left boundary and must reach the right-hand boundary, which defines the target ($x = 400~\rm nm$), while remaining within the track. An RL controller selects the direction of a fixed-magnitude driving current. Fig.~\ref{fig:figure1}a) illustrates the feedback loop and the resulting skyrmion motion through the pinning landscape: each selected current direction is applied for one control interval, after which the controller uses the observed motion to choose the next direction.

We compare our RL controller's performance with two reference strategies: a naive constant-direction drive that produces horizontal skyrmion motion in the absence of defects, and a numerically optimized minimum-time driving with full knowledge of the pinning landscape. Fig.~\ref{fig:figure1} shows representative trajectories generated by all three strategies in landscapes containing one a), two b), and three c) defects.

We model the skyrmion as an axisymmetric and rigid spin texture whose centre moves according to the Thiele equation under the applied current and pinning forces~\cite{thiele1973steady, masell2021current}. 
The full model and numerical implementation are detailed in Sec.~\ref{sec:methods_Thiele}.
The skyrmion is driven by a current of fixed magnitude via spin-transfer-torques (STT)~\cite{ralph2008spin, jonietz2010spin} 
The corresponding spin-current velocity is given by
\begin{equation}
\label{eq:u_STT}
\mathbf{u}_{\rm STT}(t) = u_0 \big[\cos\theta(t), \sin\theta(t)\big],
\end{equation}
where $u_0$ is the fixed drive magnitude and $\theta(t)$ is the angle of the applied current relative to the positive $x$-axis along the track. The RL controller’s action is to select this angle from eight discrete values:
\[
\theta(t) \in \left\{ \frac{n\pi}{4} \,\middle|\, n=0,\ldots,7 \right\}.
\]
Each selected direction $\theta(t)$ is applied for one control interval $\Delta t$. We encode this control action as an eight-dimensional action vector $\mathbf a(t)$, with the entry corresponding to the selected current direction set to one and all other entries set to zero.

At the end of each control interval, we construct a 12-dimensional snapshot from the skyrmion’s position and velocity at time $t$ and the action vector representing the previously applied current direction as
\begin{equation}
    \mathbf{s}(t)=
    \big[x(t),y(t),\dot{x}(t),\dot{y}(t),
    \mathbf{a}(t-\Delta t)\big],
    \label{eq:snapshot}
\end{equation}
where $x(t)$ and $y(t)$ are the coordinates of the skyrmion centre. To capture its recent dynamical response to the driving current and local pinning forces, we combine the four most recent snapshots into a 48-dimensional observation vector:
\begin{equation}
\mathbf{o}(t)=
\big[\mathbf{s}(t),\mathbf{s}(t-\Delta t),
\mathbf{s}(t-2\Delta t),\mathbf{s}(t-3\Delta t)\big].
\label{eq:stacked_obs}
\end{equation}
The controller selects the next current direction based only on this action-response history, $\mathbf{o}(t)\longrightarrow\theta(t)$. Crucially, it has no direct access to the pinning landscape: neither the defect positions nor their strengths or spatial extents are included in the observation.

We implement the RL controller as a feed-forward neural network that learns how to choose the next current direction from the observation vector $\mathbf{o}(t)$. This learned decision rule is called the policy. In our implementation, the network assigns a probability to each of the eight available directions. During training, actions (current directions) are sampled from this distribution, and the resulting skyrmion motion provides the next observation and a scalar reward used to update the policy. The reward encourages longitudinal progress toward the target and successful arrival, while penalizing excessive control steps and trajectories that leave the track. The network architecture and the RL training procedure, including the reward function, are detailed in Secs.~\ref{sec:methods_NN} and~\ref{sec:methods_RL_training}, respectively.

\subsection{Navigating around a single defect}
\label{sec:results_learning_to_navigate_single_defect}

We first train the RL controller to transport a skyrmion through landscapes containing a single attractive pinning site. Each navigation attempt, termed an \textit{episode}, begins at the prescribed initial position and ends when the skyrmion either reaches the target or exits through another track boundary, or when the time limit is reached. The defect position is independently resampled at the beginning of each episode, while its strength and spatial extent remain fixed. This exposes the controller to different encounters with a pinning site and allows it to learn how to adjust the current direction in response to the resulting motion. We quantify transport performance using the success rate  $S=N_{\mathrm{succ}}/N_{\mathrm{tot}}$, where $N_{\mathrm{succ}}$ is the number of trajectories that successfully reach the target and $N_{\mathrm{tot}}=500$ is the total number of evaluated trajectories per model and test condition. We perform eight independent training runs, which differ in the initial neural-network weights and the sequence of training landscapes. For each training run, we select a controller using a separate set of 200 defect configurations for each defect count, termed the validation set. We then evaluate each selected controller on an independent test set to obtain the principal performance results reported in this work. Test success rates are averaged across the eight selected controllers, with standard deviations quantifying variability between independent training runs.

As a reference, we apply a naive constant-direction drive
using the same dynamical model and fixed drive magnitude $u_0$. Its direction is held at $\theta = \pi/4$, compensating for the skyrmion Hall angle of $-\pi/4$ for the chosen parameters and producing horizontal motion of the skyrmion toward the target in the absence of pinning. 
Fig.~\ref{fig:figure1}a) illustrates their contrasting responses to a single pinning site. In this representative configuration, the reference constant-direction drive leads to pinning of the skyrmion. The learned controller instead adjusts the current direction, guiding the skyrmion around the pinning region and restoring forward transport. 

Our RL controller achieves a substantial improvement in transport reliability compared with naive constant-direction driving. Fig.~\ref{fig:figure2}a) shows how the validation success rate evolves over training iterations. In each iteration, we collect skyrmion observations, applied current directions, and rewards from simulated trajectories and use these data to update the RL controller. As shown in Fig.~\ref{fig:figure2}b), the single-defect-trained controller achieves a superior average test success rate of 98.2\%, compared with 59.8\% for the naive constant-direction reference. Having established reliable navigation around an individual pinning site, we next examine whether the learned strategy transfers to landscapes containing multiple defects.

\subsection{Single-defect training transfers to multi-defect landscapes}
\label{sec:results_transfer_to_multi_defect}

\begin{figure}[tbp]
    \centering
    \includegraphics[width=\linewidth]{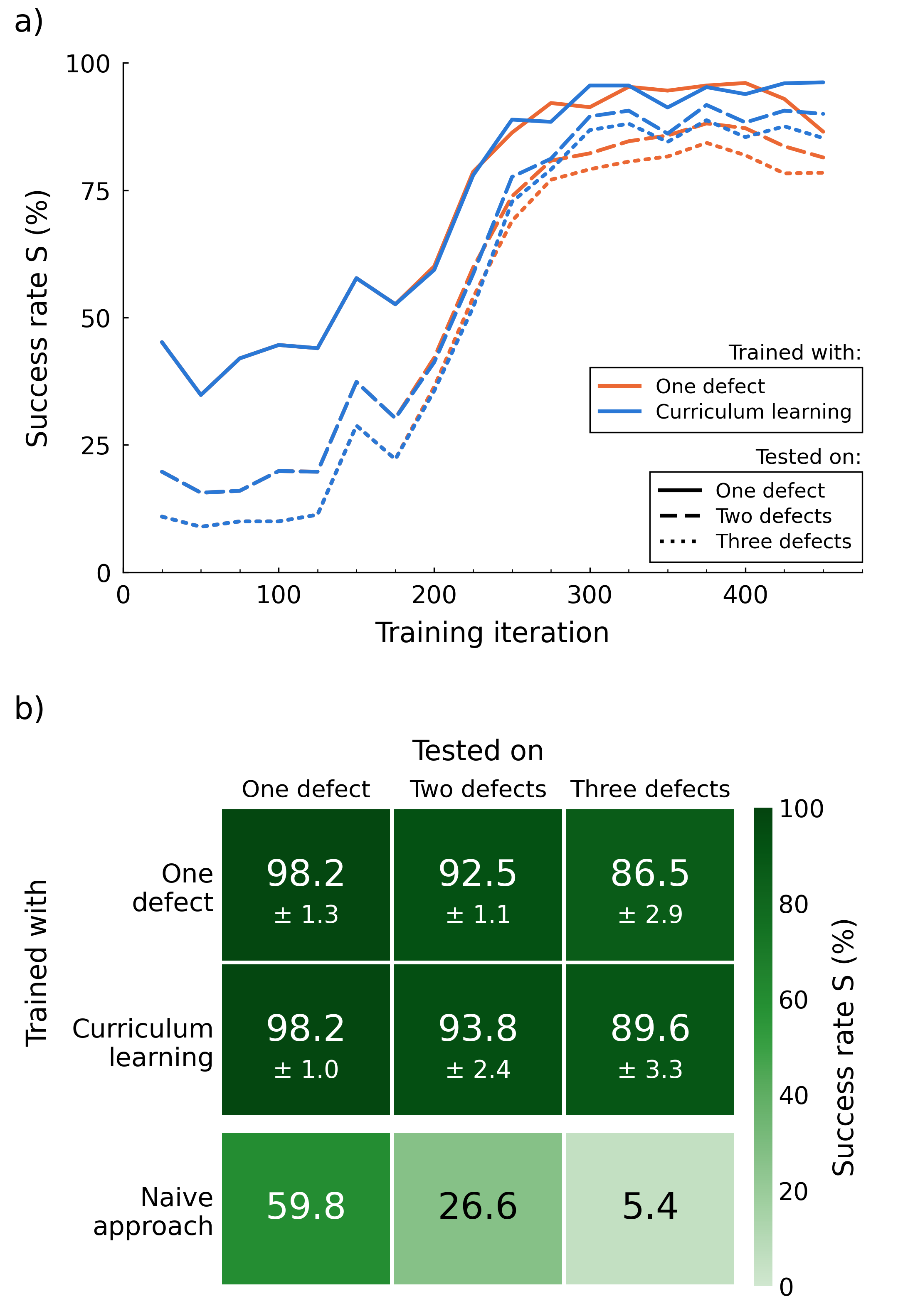}
    \caption{
    \textbf{Learned feedback enables reliable skyrmion transport across multiple pinning sites,} with success rate defined as the fraction of attempts reaching the target boundary.
    a) Evolution of the success rate of the validation data set during training on single-defect configurations (orange) and with a curriculum progressing from one to three defects (blue). Solid, dashed, and dotted curves correspond to evaluation with one, two, and three defects, respectively; curves are averaged over eight independent training runs. b) Success rates for the test data set for selected controllers, with rows identifying the training method and columns the number of defects encountered during transport. Entries give the average and standard deviation across eight independently trained controllers. Single-defect training produces feedback that remains effective when additional pinning sites are introduced, whereas transport under naive constant-direction driving deteriorates sharply (bottom row). Curriculum learning further improves transport through multiple defects while preserving the performance for a single defect.}
    \label{fig:figure2}
\end{figure}

We evaluate the same controllers without further training on independently generated landscapes containing two or three defects. The defect strength and spatial extent, initial skyrmion position, and driving parameters remain unchanged. Fig.~\ref{fig:figure2} shows that the success rate remains high at 92.5\% for two defects and 86.5\% for three defects, compared with 26.6\% and 5.4\%, respectively, for the naive constant-direction reference. Supplementary Videos 1–3 illustrate representative skyrmion trajectories through one, two, and three-defect landscapes. Although performance decreases with increasing defect count, the controller trained exclusively on single-defect configurations remains substantially more reliable than constant-direction driving.
This successful transfer of performance to multi-defect landscapes suggests that the controller has learned a generalizable response to pinning forces. A control strategy learned from a single defect can thus be applied to landscapes containing two or three defects, without prior knowledge of their number or arrangement.

\subsection{Curriculum learning improves transport through complex disorder}
\label{sec:results_curriculum_learning}
To improve transport through multi-defect landscapes, we employ curriculum learning~\cite{bengio2009curriculum, wang2021survey}, a training strategy in which tasks become progressively more challenging, which we implement by gradually increasing the complexity of the pinning landscape.

We begin training with single-defect configurations, following the feedback-control approach described in Sec.~\ref{sec:results_learning_to_navigate_single_defect}. Once the skyrmion reaches the target in at least 80\% of the preceding 200 episodes, we increase the maximum number of defects from one to two, and subsequently to three when the same criterion is met again. For each attempt, we randomly select the number of defects with equal probability between one and the current maximum, allowing the controller to learn transport strategies in increasingly complex pinning landscapes while continuing to train on simpler ones.

Fig.~\ref{fig:figure2}b) compares the average test success rates achieved through curriculum learning and single-defect training. Curriculum learning increases the average success rate from 92.5\% to 93.8\% for two defects and from 86.5\% to 89.6\% for three defects, while maintaining the single-defect success rate of 98.2\%. The improvement is therefore most pronounced in the three-defect landscapes, where single-defect training exhibits the greatest reduction in transport reliability. These results show that progressive exposure to multiple pinning sites provides a modest improvement beyond the transfer already achieved through single-defect training. 

\begin{figure*}[tbp]
    \centering
    \includegraphics[width=\linewidth]{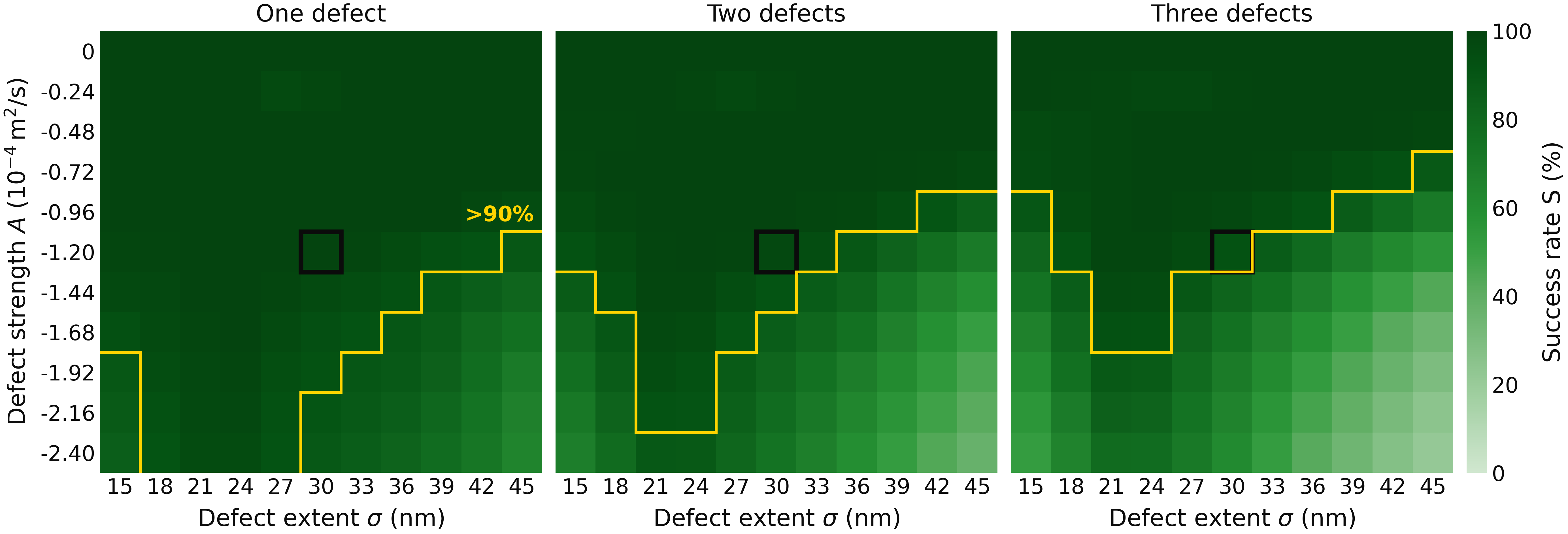}
    \caption{\textbf{Robust of skyrmionn transport to unseen pinning conditions} Transport success rates of the best-performing curriculum-trained controller as the defect strength $A$ and spatial extent $\sigma$ are varied in landscapes containing one, two, and three defects (left to right). Black squares mark the training parameters, $A_0 = -1.2 \times 10^{-4}~\rm{m^2/s}$  and $\sigma_0$ = 30~nm; yellow lines mark the 90\% success rate threshold. Without retraining, our RL controller maintains reliable skyrmion transport across a broad range of defect properties, including stronger pinning than encountered during training.}
    \label{fig:figure3}
\end{figure*}

\subsection{Robustness to unseen pinning conditions without retraining}
\label{sec:results_robustness}
Extending learned skyrmion control to real materials requires robustness to variations in defect strength and spatial extent beyond the specific conditions encountered during training. We test this capability using the curriculum-trained controller with the highest validation success rate, trained at a fixed defect strength $A_0$ and spatial extent $\sigma_0$. We vary the defect strength $A$ and spatial extent $\sigma$ over $A/A_0\in[0,2]$ and $\sigma/\sigma_0\in[0.5,1.5]$, while keeping all other dynamical and control parameters unchanged. Across all tested pinning conditions, the controller selects current directions using the learned feedback policy, with no further updates to the network parameters.

Fig.~\ref{fig:figure3} reports the resulting transport success rates for landscapes containing one, two, and three defects. An extended region of reliable transport emerges, with success rates approaching 100\% for many combinations of defect strength and spatial extent, including defects stronger than those encountered during training. The persistence of high success rates away from the training parameters demonstrates that the learned feedback strategy accommodates substantial changes in pinning conditions without retraining.

As expected, large, strong defects make skyrmion transport more challenging, leading to lower success rates. However, we also observe reduced success rates for small, strong defects. We attribute this to the steep gradients of the pinning potential, which generate large forces and increase the likelihood of skyrmion trapping. With an increasing number of defects, overlapping pinning potentials on average further enhance trapping and reduce transport success rates.

These results suggest that a controller trained under fixed pinning conditions can tolerate substantial variations in defect properties, supporting its potential applicability to skyrmion transport in real materials.

\subsection{Transport efficiency relative to a minimum-time benchmark}
\label{sec:results_transport_efficiency}

\begin{figure}[t]
    \centering
    \includegraphics[width=\columnwidth]{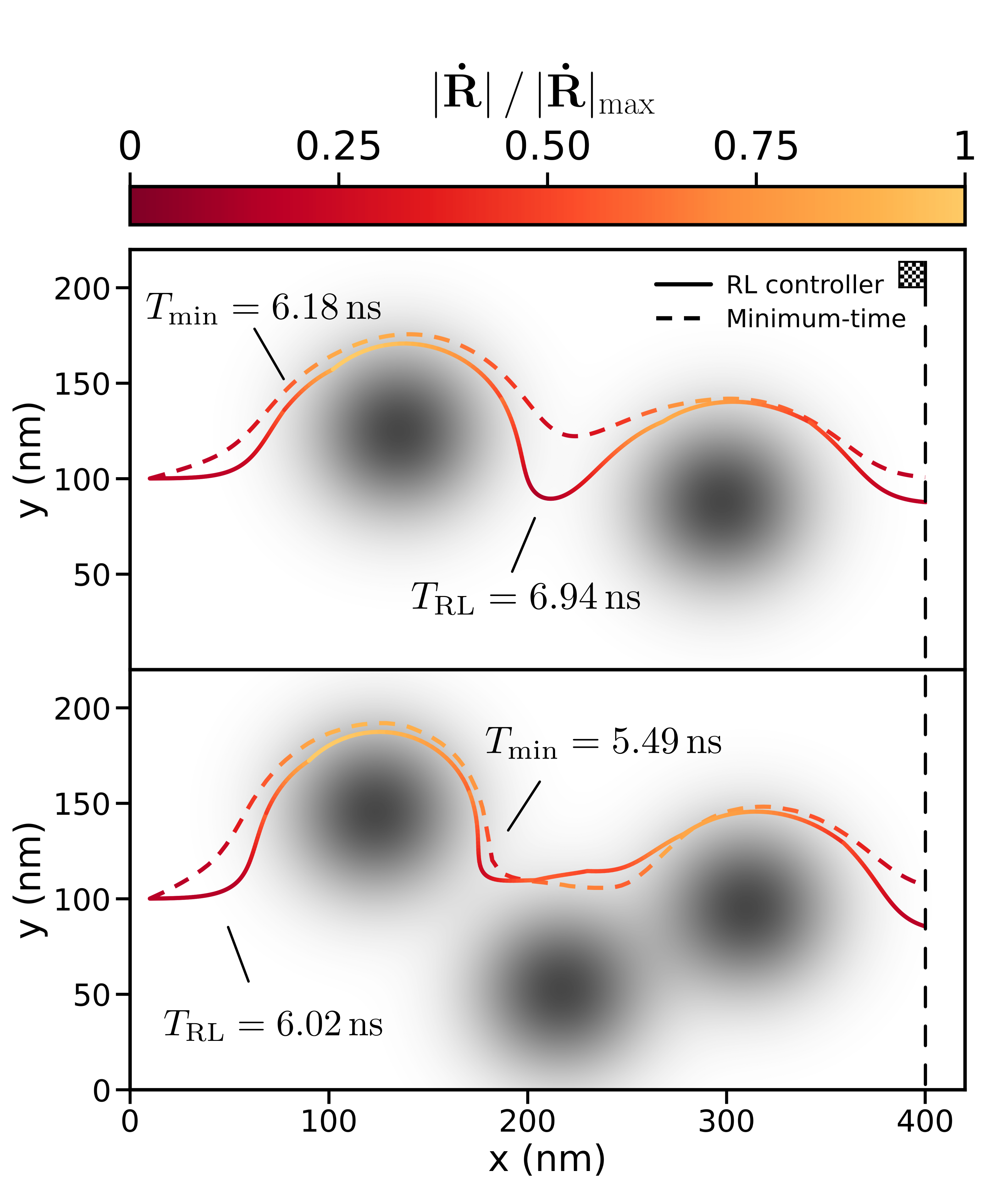}
    \caption{\textbf{Speed comparison of RL and minimum-time trajectories.}
    Representative skyrmion trajectories generated by the RL controller (solid) and numerical minimum-time optimization (dashed) in landscapes containing two defects (top) and three defects (bottom). Colors indicate
    the normalized skyrmion speed
    $|\dot{\mathbf R}|/|\dot{\mathbf R}|_{\rm max}$, with
    $|\dot{\mathbf R}|_{\rm max}=186.1~\mathrm{m/s}$ (top) and
    $201.1~\mathrm{m/s}$ (bottom). The RL trajectories exhibit substantial speed variations, including local acceleration near defects that can partly compensate for the additional distance travelled along longer paths.}
    \label{fig:figure4}
\end{figure}

Finally, we evaluate transport efficiency by comparing the time required for the RL-controlled skyrmion to reach the target, $T_{\rm RL}$, with the numerically optimized minimum travel time, $T_{\rm min}$. The minimum-time benchmark is obtained with full knowledge of the pinning landscape, allowing continuously varying current directions while restricting the skyrmion to forward motion along the track. Details of the optimization procedure are provided in Sec.~\ref{sec:methods_minimum_time}.

Tab.~\ref{tab:travel_times} summarizes the average travel times for landscapes containing one, two, and three defects. Configurations in which the RL controller times out are excluded from both datasets, ensuring that the comparison uses identical defect configurations. For this retained set, the average RL travel time lies within 10\% of the benchmark for each defect count. Unlike the RL controller, the minimum-time optimization can anticipate defects and adjust the current direction before their influence becomes apparent in the skyrmion's motion. Such prior knowledge of the pinning landscape is generally unavailable in experiments. Nevertheless, the RL controller achieves transport times close to this optimized benchmark using only local dynamical feedback. 

Fig.~\ref{fig:figure4} complements this comparison by showing the speed variations along representative learned and optimized trajectories. The learned and optimized trajectories follow similar broad routes around the pinning regions, but differ in their local behaviour. The colour-coded speed profiles highlight how defect-induced acceleration~\cite{muller2015capturing, gonzalez2019analytical} can partly compensate for additional travel distance along a longer RL trajectory. Efficient transport therefore depends on both the route taken and the speed attained along it, allowing the learned controller to benefit from the dynamical influence of the defects.

\begin{table}[ht]
    \setlength{\tabcolsep}{4pt}
\renewcommand{\arraystretch}{1.2}

\begin{tabular*}{\columnwidth}{@{\extracolsep{\fill}}lccc@{}}
  \hline
  \# defects & $T_{\rm min}$ (ns) & $T_{\rm RL}$ (ns)
          & Relative increase \\
  \hline
  One   & $8.82 \pm 0.72$ & $9.32 \pm 1.11$ & $5.7\,\%$ \\
  Two   & $7.19 \pm 0.78$ & $7.78 \pm 0.76$ & $8.2\,\%$ \\
  Three & $6.22 \pm 1.13$ & $6.82 \pm 1.40$ & $9.7\,\%$ \\
  \hline
  Overall & $7.54 \pm 1.38$ & $8.10 \pm 1.50$ & $7.4\,\%$ \\
  \hline
\end{tabular*}
\caption{Average travel times ($\pm$ standard deviation) for the numerically optimized minimum-time benchmark and the RL controller, evaluated on 18, 16, and 13 defect configurations containing one, two, and three defects, respectively. Both approaches use identical configurations; those in which the RL controller times out are excluded from both datasets. Standard deviations describe variability across configurations. The relative increase is calculated from the average travel times as $(\overline{T}_{\rm RL}-\overline{T}_{\rm min})/\overline{T}_{\rm min}$ and expressed as a percentage.}
\label{tab:travel_times}
\end{table}

\section{Discussion}

Our results demonstrate that RL can exploit the skyrmion's dynamical response to pinning forces to achieve reliable transport through disordered landscapes without prior knowledge of the defect configuration. Transfer from single-defect training to multi-defect landscapes suggests that the controller learns a reusable response to local pinning forces. Curriculum learning further improves transport through increasingly complex disorder, while robustness to unseen defect strengths and spatial extents shows that the learned strategy is not restricted to the training conditions. Together, these findings demonstrate that effective navigation can emerge from dynamical feedback without prescribing trajectories or mapping the pinning landscape.

The learned controller also achieves efficient transport, with average travel times within 10\% of the numerically optimized benchmark for configurations successfully completed by RL. This is notable because the benchmark has full knowledge of the pinning landscape and can anticipate defects, whereas RL relies only on recent motion and applied currents. Moreover, defect-induced changes in skyrmion velocity can facilitate transport: local acceleration may compensate for longer trajectories, showing that the fastest route need not be the geometrically shortest.

A natural extension of our work is to allow defect strengths and spatial extents to vary independently within each landscape and to include repulsive defects. Extending curriculum learning to progressively stronger and more varied defects could improve robustness to heterogeneous disorder. Beyond increasing the complexity of the pinning landscapes, transport efficiency might also benefit from greater flexibility in the driving current. Here, the controller selects among eight directions separated by $\pi/4$, each held for a control interval $\Delta t$. Allowing finer angular resolution or shorter control intervals could enable more precise adaptation to local pinning forces.

Another promising direction is to extend the approach beyond the rigid-skyrmion Thiele description used here. Micromagnetic simulations could capture skyrmion deformations near strong pinning sites, as well as thermal fluctuations, internal modes, and possible annihilation. This would provide an opportunity to investigate how learned navigation strategies perform when the internal dynamics and stability of the magnetic texture become important.

For a possible experimental realization of feedback-controlled skyrmion transport, electrical detection using magnetic tunnel junctions~\cite{zhao2024electrical} could provide a starting point for position-sensitive readout, while multiple independently driven contacts might enable control of the in-plane current direction. Future studies could explore the influence of longer control intervals, feedback delays, and measurement noise, beyond the idealized 20~ps update interval considered here. Allowing the controller to adjust both the current direction and magnitude could further improve transport efficiency while accounting for the associated driving cost.

Beyond transport control, the skyrmion's dynamical response could also provide information about the underlying material disorder. Within a calibrated dynamical model, its motion under known driving currents could be used to infer local pinning forces along the trajectory. Combining such information with feedback control could enable simultaneous navigation and characterization of the pinning landscape, allowing the skyrmion to act as an active probe of its environment. 

More broadly, our findings suggest opportunities for adaptive magnetic devices that exploit their own dynamical response to both navigate and characterize material disorder.

\section{Methods}
We first describe the Thiele model of skyrmion motion and pinning, followed by the controller’s inputs, available actions, and neural-network architecture. We then detail the RL reward function, training, and evaluation procedures before presenting the numerical trajectory optimization used to construct the minimum-time benchmark.

\subsection{Thiele model of skyrmion dynamics with pinning}
\label{sec:methods_Thiele}
We model the skyrmion as a rigid, axisymmetric spin texture whose internal structure remains unchanged during motion. Its dynamics is described by the position of its centre, $\mathbf R(t)=\big[x(t),y(t)\big]$, which evolves according to the Thiele equation~\cite{thiele1973steady, masell2021current}
\begin{equation}
    \mathbf{G}\times(\mathbf{\dot{R}-\mathbf{u}_{\rm STT})}+D(\alpha\mathbf{\dot{R}-\beta\mathbf{u}_{\rm STT})}+\nabla V(\mathbf{R}) = 0.
    \label{eq:Thiele}
\end{equation}
Here, $\mathbf G=G \,\hat{\mathbf z}$ is the gyrovector, and $\alpha$ and $\beta$ are the Gilbert damping and non-adiabaticity parameters, respectively. For the assumed axisymmetric texture, the in-plane dissipative tensor is isotropic and can be represented by the dimensionless scalar $D$. We hold $D$ constant and describe material inhomogeneities through the effective pinning potential $V(\mathbf R)$, neglecting changes in the skyrmion profile and its dissipative response during motion. The spin-current velocity $\mathbf{u}_{\rm STT}$ is defined in Eq.~\eqref{eq:u_STT}.

The effective pinning potential $V$ has units of $\mathrm{m^2s^{-1}}$ and is represented as a superposition of localized attractive Gaussian potentials,
\begin{equation}
\begin{aligned}
V(\mathbf{R})
&=
\sum_{i=1}^{N_{\rm def}}
V_i(\mathbf{R};\mathbf{d}_i),
&& \text{(a)}
\\[0.5em]
V_i(\mathbf{R};\mathbf{d}_i)
&=
A\exp\!\left[
-\frac{\lvert \mathbf{R}-\mathbf{d}_i\rvert^2}{2\sigma^2}
\right],
&& \text{(b)}
\end{aligned}
\label{eq:Gaussian_pinning}
\end{equation}
where $N_{\rm def}$ is the number of defects and $\mathbf{d}_i$ is the centre of defect $i$. The parameter $A<0$ sets the depth of the pinning potential, while $\sigma$ determines its spatial extent. All defects within a given landscape share the same $A$ and $\sigma$.

We solve the Thiele equation for the instantaneous skyrmion velocity and integrate the position using the forward Euler scheme with a time step of $dt$. Each selected current direction is held constant for a control interval of $\Delta t$, after which the controller receives an updated observation $\mathbf{o}(t)$ and selects the next direction.
The dynamical and control parameters are summarized in Tab.~\ref{tab:sim_parameters}.

The simulated track extends over $0\leq x\leq400~\mathrm{nm}$ and $0\leq y\leq200~\mathrm{nm}$. Each navigation attempt begins at the fixed position $\mathbf R_0=\big[10,100\big]~\mathrm{nm}$. Defect centres are sampled independently and uniformly from the rectangular region $x\in[80,320]~\mathrm{nm}$ and $y\in[40,160]~\mathrm{nm}$.

\begin{table}[t]
    \centering

    \setlength{\tabcolsep}{6pt}
    \renewcommand{\arraystretch}{1.2}

    \begin{tabular}{p{0.6\columnwidth} p{0.3\columnwidth}}
        \toprule
        \textbf{Parameter} & \textbf{Value} \\
        \midrule
        Spin-current speed $u_0$              & $27.12\,\mathrm{m/s}$\\
        Gyrovector magnitude $G$            & $-4\pi$\\
        Isotropic dissipative coefficient $D$           & 4$\pi$ \\
        Gilbert damping $\alpha$           & 0.1 \\
        Non-adiabaticity $\beta$            & $-9/11$ \\
        Defect strength $A$            & $-1.2\times10^{-4}~\rm{m^2/s}$ \\
        Defect extent $\sigma$           & 30~nm\\
        Control interval $\Delta t$         & $20\,\mathrm{ps}$ \\
        Integration timestep $\mathrm{d}t$               & $0.8\,\mathrm{ps}$ \\
        \bottomrule 
    \end{tabular}
\caption{Parameters used for the Thiele simulations and current control. The listed defect strength $A$ and spatial extent $\sigma$ define the nominal training conditions. All parameters are kept constant for training and validation. For the robustness analysis we vary $A$ and $\sigma$ around the given values.}
\label{tab:sim_parameters}
\end{table}

\subsection{Observation space, action space, and neural network architecture}
\label{sec:methods_NN}
At each control step the controller receives the stacked observation $\textbf{o}(t)$ defined in Eq.~\eqref{eq:stacked_obs}.  Before entering the neural network, the position coordinates are linearly rescaled to $[-1,1]$ using the corresponding dimensions of the track. The velocity components are transformed according to 
$\big[\dot{x}(t),\dot{y}(t)\big]
\longmapsto
\Big[
\tanh\!\frac{\dot{x}(t)}{\tilde{v}},
\tanh\!\frac{\dot{y}(t)}{\tilde{v}}
\Big]$, where $\tilde{v}= 500~\rm m/s$ is a reference velocity scale used for normalization. At the first control step of each episode, the present snapshot contains the rescaled position coordinates $[-0.95, 0]$, zero velocity components, and an eight-dimensional zero vector indicating that no previous action has been applied. This snapshot is repeated four times to initialize the 48-dimensional observation. Before entering the neural network, each of the 48 components is standardized by subtracting its running mean and dividing by its
running standard deviation. These statistics are accumulated over
all observations collected during training and held fixed during
evaluation at the values stored with the selected checkpoint.

The feed-forward neural network contains two fully connected hidden layers with $256$ units per layer and $\tanh$ activation functions. The shared hidden layers feed two separate output layers, termed the policy and value heads. The policy head produces eight scores, which are converted into the conditional probabilities $\pi(\theta(t)\mid\mathbf o(t))$ of selecting the eight current directions. The value head estimates the expected discounted sum of future rewards from the current observation, given by $\mathcal{V}(\mathbf{o}(t))$. During training, actions are sampled from the policy distribution. During evaluation, the direction with maximum policy probability is selected deterministically. All linear layers are initialized orthogonally with zero biases, using weight scaling factors of $\sqrt{2}$, $0.01$, and $1$ for the hidden layers, policy head, and value head, respectively.

\subsection{Reinforcement learning reward, training, and evaluation}
\label{sec:methods_RL_training}
We train the neural-network controller using a reward function that encourages forward motion and successful arrival at the target, while penalizing excessive travel time and exits through other track boundaries. Each training episode starts at $\mathbf{R}_0$ in a fixed defect landscape and ends when the skyrmion reaches the target at $x=400~\mathrm{nm}$, exits through another boundary, or reaches the time limit of $1500$ control steps ($T_{\rm max}=1500\Delta t$). The latter two outcomes are counted as unsuccessful during evaluation.

Overall, we consider two training regimes: single-defect training and curriculum learning progressing from one to three defects. Each regime comprises eight independent training runs, with random seeds determining the network initialization and sequence of training landscapes.  Defect positions are sampled according to the distribution specified in Sec.~\ref{sec:methods_Thiele}.

\textbf{Reward:} At each control step, we assign the reward
\begin{equation}
r(t) = r_{\mathrm{prog}}\left[x(t)-x(t-\Delta t)\right]
- r_{\mathrm{step}}
+ r_{\mathrm{goal}}\mathbb{I}_{\mathrm{goal}}
- r_{\mathrm{fail}}\mathbb{I}_{\mathrm{fail}},
\label{eq:reward}
\end{equation}
where $r_{\rm prog}$ weights longitudinal progress, $r_{\rm step}$ is a constant per-step cost, $r_{\rm goal}$ rewards arrival at the target, and $r_{\rm fail}$ penalizes exits through non-target boundaries. The indicators $\mathbb{I}_{\rm goal}$ and $\mathbb{I}_{\rm fail}$ equal one when the corresponding terminal event occurs and zero otherwise. No direct penalty is imposed on transverse motion within the track, allowing lateral detours. The progress term provides a reward signal at every control step, while the per-step cost encourages faster transport.
During training, a discount factor $\gamma=0.99$ gives progressively less weight to delayed rewards. For episodes truncated at the time limit, the training target includes the value network’s estimate of the remaining discounted reward, accounting for the expected continuation beyond the simulation cutoff. Truncation carries no additional terminal penalty, and an unfinished trajectory receives no goal reward.

\textbf{Training:}
The controller is trained using proximal policy optimization (PPO) with generalized advantage estimation (GAE)~\cite{schulman2017proximal}. Each training iteration in Fig.~\ref{fig:figure2}a) corresponds to one PPO update. For each update, 16 independent navigation simulations run in parallel for 512 control steps each, producing 8192 transitions. Each transition records one control step, including the observation, chosen current direction, resulting reward, and next observation. These data form a training batch, which is processed for 10 epochs, each comprising one complete pass through all the transitions. Within each epoch, the network is updated using subsets called minibatches, each containing 2048 transitions. We use the Adam optimizer with a learning rate of $3\times10^{-4}$ and a maximum gradient norm of 0.5. Each model is trained for 450 PPO updates, corresponding to approximately $3.7\times10^6$ control steps summed over the parallel simulations. The remaining PPO and reward parameters are summarized in Tab.~\ref{tab:ppo_parameters}.

\textbf{Validation:} Every 25 training iterations, we save a version of the network, termed a checkpoint, and evaluate it on a separate validation set containing 200 configurations for each defect count: one, two, and three. The validation configurations are generated using a random seed independent of those used for training. For each run, we select the checkpoint with the highest validation success rate averaged over the three defect counts.

\textbf{Test:}
The eight selected controllers from each training regime are then evaluated on a test set containing 500 configurations per defect count. This set is generated using a third random seed and is disjoint from both the training and validation configurations. Fig.~\ref{fig:figure2}b) reports the average and standard deviation of the resulting test success rates across the eight controllers. The standard deviation quantifies variability between independently trained controllers. 

\begin{table}[t]
    \centering
    \setlength{\tabcolsep}{6pt}
    \renewcommand{\arraystretch}{1.2}

    \begin{tabular}{p{0.5\columnwidth} p{0.3\columnwidth}}
        \toprule
        \textbf{Parameter} & \textbf{Value} \\
        \midrule
        $r_{\rm prog}$                   & 0.05~nm$^{-1}$\\
        $r_{\rm step}$                  & 0.01\\
        $r_{\rm goal}$                  & 50\\
        $r_{\rm fail}$                  & 20\\
        PPO clipping parameter  $\epsilon$            & 0.2 \\
        GAE parameter $\lambda$           & 0.95 \\
        Value loss coefficient           & 0.5\\
        Entropy loss coefficient         & 0.01\\
        \bottomrule
    \end{tabular}
\caption{Proximal Policy Optimization (PPO) hyperparameters and reward coefficients used for both single-defect and curriculum training. The reward coefficients favour longitudinal progress and arrival at the target, while penalizing longer transport times and exits through non-target boundaries.}
\label{tab:ppo_parameters}
\end{table}

\subsection{Minimum-time trajectory optimization}
\label{sec:methods_minimum_time}
We benchmark our RL transport efficiency against numerically optimized minimum-time skyrmion trajectories obtained using the same Thiele dynamics and full knowledge of the defect landscape. For each defect configuration, we denote the travel time of the numerically optimized benchmark by $T_{\rm min}$. Trajectories connect the initial position to the target while remaining inside the track, with a free final transverse position and no prescribed terminal skyrmion velocity. 

Solving the Thiele equation for the local velocity gives
\begin{equation}
    \dot{\mathbf R}
    = \mathbf{w}
    + v_{\rm J}\mathcal R(\theta_{\rm H})
    \hat{\mathbf u}_{\rm STT},
    \label{eqn:ThieleShort}
\end{equation}
where $\mathbf{w}$ is the velocity contribution induced by the pinning potential, the quantity $v_{\rm J}$ is the magnitude of the current-induced skyrmion velocity in the absence of pinning, and $\hat{\mathbf u}_{\rm STT}$ is the unit vector along the applied current direction. They are given by
\begin{equation}
\mathbf{w} =
\frac{\mathbf{G}\times\nabla V-\alpha D\nabla V}
{G^2+\alpha^2 D^2}.
\label{eq:Thiele_short_w}
\end{equation}
and
\begin{equation}
v_{\mathrm J} =
u_0 \sqrt{
\frac{G^2+\beta^2 D^2}
     {G^2+\alpha^2 D^2}
}.
   \label{eq:Thiele_short_v_J}
\end{equation}
The rotation matrix $\mathcal R(\theta_{\rm H})$ rotates the spin-current direction through the Hall angle, defined by
\begin{equation}
\tan\theta_{\mathrm H} =
\frac{GD(\alpha-\beta)}
     {G^2+\alpha\beta D^2}.
         \label{eqn:HallAngle}
\end{equation}
We restrict the admissible trajectories to strictly rightward motion, $\dot x>0$, allowing the parametrization $\mathbf R(x)=\big[x,y(x)\big]$. The travel time along a path is given by 
\begin{equation}
    T[y(x)]= \int_{x_0}^{x_{\rm fin}}
\frac{\sqrt{1+y'^2}}{v_{\parallel}}\,\mathrm dx = \int_{x_0}^{x_{\rm fin}}\mathcal T(x,y,y')\,\mathrm dx,
\label{eq:travel_time}
\end{equation}
where $y'=\mathrm dy/\mathrm dx$, $v_{\parallel}$ is the speed along the path, $\mathcal T=\mathrm dt/\mathrm dx$, and $x_0$ and $x_{\rm fin}$ are the initial and final longitudinal coordinates where the skyrmion starts and reaches the target line, respectively. Substituting $
\dot{\mathbf R}=[1,y']/\mathcal T$ into the fixed-drive constraint $|\dot{\mathbf R}-\mathbf w|=v_{\rm J}$, obtained from Eq.~\eqref{eqn:ThieleShort} yields a quadratic equation in $\mathcal T(x,y(x),y'(x))$. Selecting the solution with the largest positive longitudinal velocity gives
\begin{equation}
\mathcal T=\frac{1+y'^2}
{w_x+w_y y'+\sqrt{(w_x+w_y y')^2+(v_{\rm J}^2-|\mathbf{w} |^2)(1+y'^2)}}.
\label{eq:travel_time_functional}
\end{equation}

We minimize the travel-time functional of Eq.~\eqref{eq:travel_time} in two stages~\cite{borndoerfer2021a}. First, candidate routes are identified on a nonuniform spatial grid with finer resolution near the pinning sites. Straight segments connect points in successive grid columns, and their travel times $T$ are evaluated by numerically integrating $\mathcal T$ using Gauss–Legendre quadrature. Dynamic programming retains the fastest admissible route to each grid point~\cite{bellman1958on}. 
We compare routes ending at all grid points in the final column, allowing the final transverse position to vary freely within the track.

As the initial grid search may miss alternative routes or could produce poorly resolved paths, we perform additional searches with prescribed passage constraints. To this end, nearby defects are grouped into clusters, with defect centres separated by at most $3\sigma_0$. Paths are then constrained to pass either above or below each cluster. For configurations containing multiple clusters, all possible combinations of above- and below-cluster passages are considered. The resulting paths, together with the initial grid-search solution, serve as starting points for the subsequent continuous refinement.

Second, the grid paths initialize smooth trajectories represented by cubic B-splines~\cite{zhou2019robust}, which represent the path as a smooth piecewise-cubic curve. The spline coefficients are optimized using the gradient-based local interior-point method to minimize the travel time, with the starting position fixed and coefficient bounds enforcing the track boundaries. During spline refinement, the above or below passage choices imposed in the corresponding grid search are preserved.
After refinement, the travel times and local dynamical admissibility of all candidate trajectories are reevaluated using denser quadrature. The fastest admissible trajectory is selected and optimized again with additional spline coefficients to assess convergence of both the travel time and the path shape. Finally, the required current direction is reconstructed from
\begin{equation}
    \hat{\mathbf u}_{\rm STT}(x)=
\frac{1}{v_{\rm J}}\mathcal R^{-1}(\theta_{\rm H})
\left[
\frac{\big[1,y'(x)\big]}{\mathcal T(x,y(x),y'(x))}
-\mathbf{w}(x,y(x))
\right].
\label{eq:reconstructed_current_optimal}
\end{equation}

\section*{Acknowledgements} 
We thank Markus Gansel, Maria Azhar, Alessandro Pignedoli, Markus Becherer, Fatih Özgan, Gregor Schiele, Andreas Erbslöh, and Hongbin Zhang for fruitful discussions. We acknowledge funding from the Deutsche Forschungsgemeinschaft (DFG, German Research Foundation) – Project‐ID 405553726 – CRC/TRR 270, project B12 and the Volkswagen Foundation - Project‐ID 0202848. A.~M.\ acknowledges support from the Joachim Herz Foundation through the Add-on Fellowship for Interdisciplinary Science and Transfer.

\section*{Use of generative AI}
Generative AI tools were used to assist with language editing of the manuscript and organization of the simulation and analysis code. All scientific content, methodology, results, and conclusions are the responsibility of the authors.

\bibliography{references}
\clearpage

\end{document}